\documentclass[aps,pre,amsmath,amssymb,floatfix]{revtex4}

\usepackage{graphicx}
\usepackage{xcolor}

\newcommand{\be}{\begin{equation}}
\newcommand{\ee}{\end{equation}}
\newcommand{\ba}{\begin{array}{l}}
\newcommand{\ea}{\end{array}}
\newcommand{\re}[1]{(\ref{#1})}
\newcommand{\ci}[1]{\cite{#1}}

\begin{document}

\title[Thermal diffusion equation on metric graphs]
{LINEAR AND NONLINEAR THERMAL DIFFUSION IN NETWORKS: METRIC GRAPH BASED APPROACH}

\author{$^{1}$K.~Sabirov, $^2$J.~Matrasulov, $^3$Kh.~Matyokubov}
\affiliation{$^1$Tashkent State University of Economics, 49 Islam Karimov street, 100066, Tashkent, Uzbekistan\\
$^2$EMU University, Bunyodkor Ave. 42a, Tashkent 100100, Uzbekistan\\
$^3$Urgench State University named after Abu Rayhan Biruni
14, Kh.Alimdjan str, Urgench city, 220100, Uzbekistan}

\email{karimjonsabirov80@gmail.com}


\begin{abstract}

We consider the problem of heat diffusion in branched systems and
networks on the basis of a model described in terms of the heat
equation on metric graphs. Using the explicit analytical solutions
of the latter, evolution of the temperature profile and heat flow
on each branch are computed. Extension of the study for nonlinear
regime is considered using a nonlinear heat equation on metric
graphs. It is found that in nonlinear regime is more intensive than that in linear case.
\end{abstract}


\maketitle

\section{Introduction}
Modeling heat transport in low dimensional branched systems is of importance for many practical applications in modern and emerging technologies. An important problem arising in this context is controlling the thermal diffusion. Especially, when one deals with low-dimensional branched structures or networks, the problem of such ``tunable'' heat transport becomes important, due to its relevance to possible improving functional properties of materials and device optimization. An effective way for modeling of the particle and wave transport in low-dimensional branched structures is description of such phenomena in terms of the evolution equations on metric graphs \ci{Uzy1,Hul,Kuchment04,Uzy2,Gaspard,Exner15,Pauling}.    The graph is determined as a set of bonds connected to each other at the vertices (branching points) according to some rule which is called the topology of a graph. When bonds of a graph are assigned length it is called metric graph. Topology of a graph is given in terms of the adjacency matrix which can be written as \ci{Uzy1,Uzy2}:
\begin{eqnarray}
C_{ij}=C_{ji}=\left\{\begin{array}{ccl}&1 & \mbox{ if }\; i\;
\mbox{ and }\; j\; \mbox{ are connected, }\\
& 0 & \mbox{ otherwise, }\end{array}\right. \\
i,j=1,2,...,V.\nonumber
\end{eqnarray}

Study of wave dynamics in branched systems within the metric graphs based approach can be divided into two cases: transport of the waves in linear and nonlinear regimes. Study of the linear waves in branched structures are focused mainly on so-called ``quantum graphs'' which are described in terms of linear Schrodinger or Dirac equations on metric graphs. Pioneering treatments of quantum mechanical motion in branched systems has been considered few decades ago in the Refs. \ci{Pauling}-\ci{Alex}. However, strict treatment of quantum graphs was first presented by Exner, Seba and Stovicek to describe free quantum motion on branched wires \ci{Exner1}. Later Kostrykin and Schrader derived the general boundary conditions providing self-adjointness of the Schr\"odinger operator on graphs \ci{Kost}. Bolte and Harrison extended such boundary conditions for the Dirac operator on metric graphs \ci{Bolte}. Hul et al. considered experimental realization of quantum graphs in optical microwave networks \ci{Hul}. An important topic related to quantum graphs was studied in the context of quantum chaos theory and spectral statistics \ci{Uzy1,Uzy2,Bolte,Uzy3,Harrison}. Spectral properties and band structure of periodic quantum graphs also attracted much interest \ci{Grisha1,Kotlyarov}. Despite the great progress made on the study of the evolution equations on metric graphs, moist the publications are restricted by considering pure  mathematical problems, while practical applications real physical systems remain our of the focus of research.

In this paper we consider a model of a thermal diffusion in branched structures described in terms of the linear and nonlinear heat equations on metric graphs. Motivation for the study comes from several practically important tasks, such as heat transport in branched polymers, carbon nanotube networks and many other low-dimensional branched structures appearing in condensed matter physics. The paper is organized as follows. In the next section we consider linear heat equation on metric graphs with finite-edge-lengths and construct exact solutions of the problem, obtain the plots of the temperature profile. In section 3 we consider thermal diffusion in networks with semi-infinite edge-lengths. Section 4 presents a model for thermal diffusion in  a nonlinear regime described in terms of the nonlinear heat equation on metric graphs. Finally, section 5 presents some concluding remarks.

\begin{figure}[htbp]
\centerline{\includegraphics[width=4in]{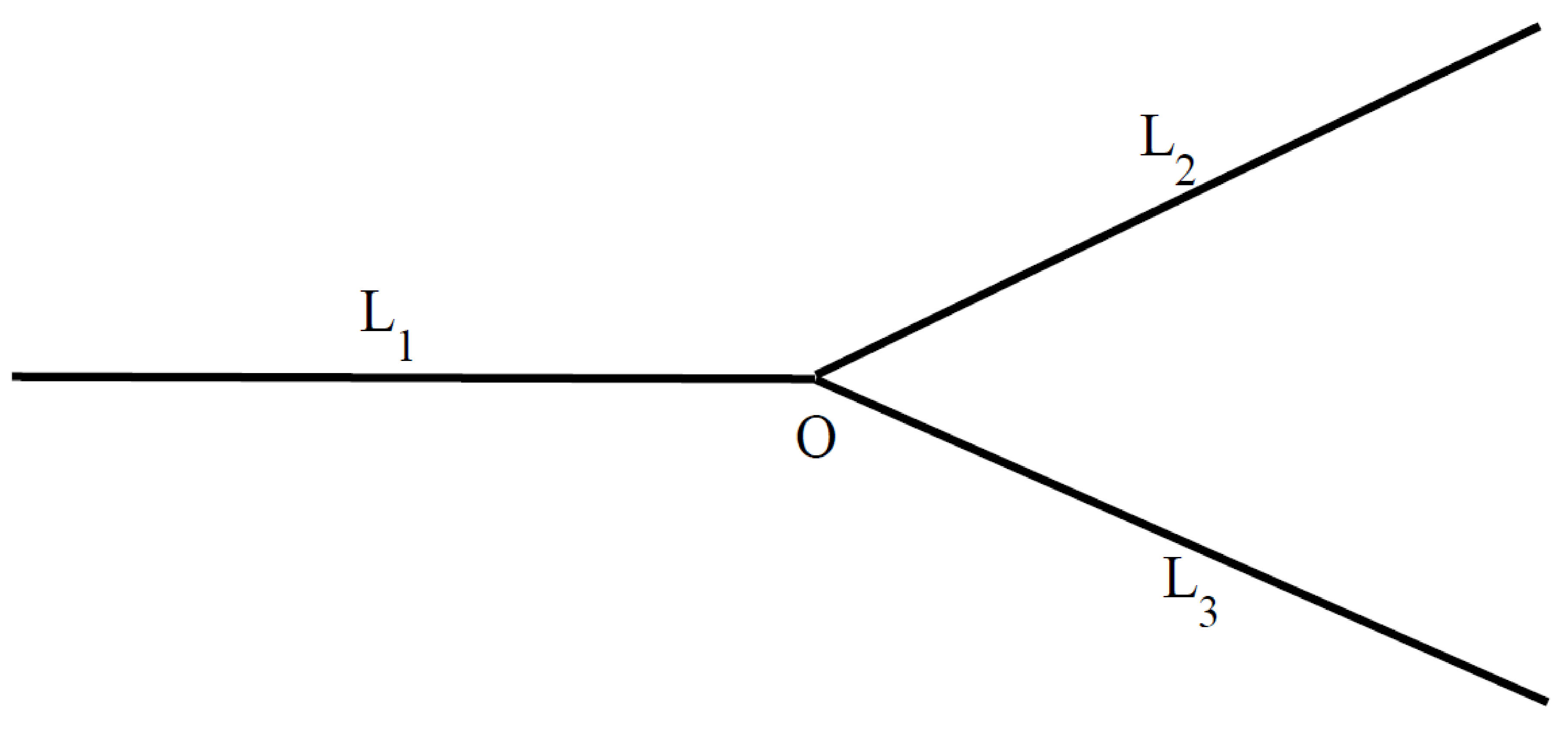}}
\caption{Metric star graph. $L_j$ is the length of
the $j$th bond with $j=1,2,3$.} \label{pic1}
\end{figure}

\section{Linear heat diffusion in networks}

Our aim is modeling the heat diffusion in branched structures
using heat equation on metric graphs. Solution of the latter  can
be constructed using that of heat equation on a finite interval.
Therefore before formulating the problem for metric graph, we will
briefly recall solution of the heat equation on a finite interval,
$(0;l)$ which is given by  \ci{HEBook1,HEBook2,HEBook3,HEBook4}
(with $c_p=1$, $\rho=1$)

\begin{figure}[th!]
\includegraphics[width=90mm]{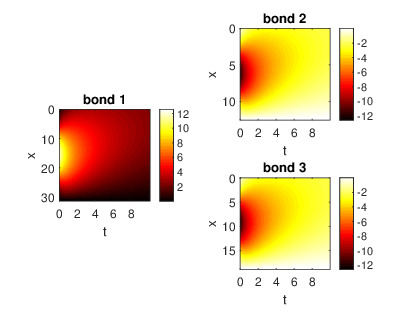}
\vspace{1mm} \caption{(Color online) Evolution of the temperature
 profile on each bond of the
star graph described by Eqs.\re{eq10}-\re{eq14} for the values of
heat conductivity $\kappa_1^2=25,\, \kappa_2^2=4,\, \kappa_3^2=9$
and bond lengths $L_1=10\pi,\, L_2=4\pi,\, L_3=6\pi.$}
\label{tprof1}
\end{figure}

\begin{equation} \frac{\partial u}{\partial t}=\kappa^2\frac{\partial^2 u}{\partial x^2},\,x\in (0,l), \label{eq1}
\end{equation}
where $u(x,t)$ is the temperature profile, $\kappa^2$ is the heat
conductivity. The boundary and initial conditions are imposed as
\begin{equation}
 u(0,t)=u(l,t)=0. \label{eq2} \end{equation}
and
\begin{equation}
 u(x,0)=f(x). \label{eq3}\end{equation}

Exact solutions of the problem \re{eq1}-\re{eq3} can be obtained
by separating variables as
\begin{equation} u(x,t)=X(x)T(t), \label{eq4} \end{equation}
that gives the general solution of Eq.\re{eq1}
\begin{equation}
u(x,t)=\sum_{n=1}^{\infty}C_{n}e^{-\frac{\pi^{2}\kappa^2n^{2}}{l^{2}}t}\sin(\frac{\pi
n}{l}x) \label{eq9}\end{equation}

In the following this solution will be used  to construct the
solution of the heat equation on metric graphs with finite bonds.
We note that mathematical aspects of the heat equation on graphs
have been earlier considered in the Refs.
\ci{HEBook5,HEGr1,HEGr2,HEGr3,HEGr4,HEGr5}. Here we will obtain
explicit solution of heat equation on metric graph and apply it
for modeling heat diffusion in networks.

\begin{figure}[th!]
\includegraphics[width=90mm]{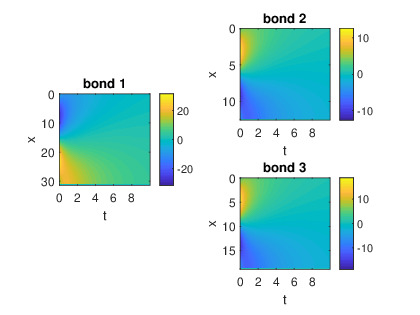}
\vspace{1mm} \caption{(Color online) Heat flux on each bond of the
star graph described by Eqs.\re{eq10}-\re{eq14} for the values of
parameters $\kappa_1^2=25,\, \kappa_2^2=4,\, \kappa_3^2=9$ and
bond lengths $L_1=10\pi,\, L_2=4\pi,\, L_3=6\pi$.} \label{hf1}
\end{figure}

Consider the star graph consisting of three bonds $b_{j}
(j=1,2,3)$ with the lengths $L_{j} (j=1,2,3)$ connected at one
vertex (see Fig.\ref{pic1}). On each bond of this graph we have
heat equation given by
\begin{equation} \frac{\partial u_j}{\partial t}=\kappa_j^2\frac{\partial^2 u_j}{\partial x^2},
\label{eq10}\end{equation}
 with $\kappa_j^2$ being the heat conductivity of each branch of
 the  graph.
Initial  condition for Eq.\re{eq10} can be imposed as
\begin{equation}
 u_{j}(x,0)=f_{j}(x).  \label{eq11}\end{equation}
To solve Eq.\re{eq10}, one needs to impose also the  boundary
conditions at the branching point (vertex) of graph and at the
bond edges. At the bonds edges we can impose Dirichlet boundary
conditions given by
\begin{equation}
 u_{j}(L_{j})=0,
\label{eq12}\end{equation} while  the vertex boundary conditions
can be imposed as
\begin{equation}
u_{1}(0,t)=u_{2}(0,t)=u_{3}(0,t) \label{eq13}\end{equation}
\begin{equation}
\left.\left(\kappa_1^2\frac{\partial u_{1}}{\partial
x}+\kappa_2^2\frac{\partial u_{2}}{\partial x}+
\kappa_3^2\frac{\partial u_{3}}{\partial x}\right)\right|_{x=0}=0.
\label{eq14}\end{equation}

\begin{figure}[th!]
\includegraphics[width=90mm]{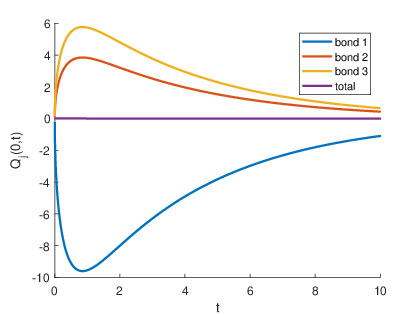}
\vspace{1mm} \caption{(Color online) Time dependence of heat flux
at the vertex calculated from each bond of the star graph
described by Eqs.\re{eq10}-\re{eq14} for the values of parameters
$\kappa_1^2=25,\, \kappa_2^2=4,\, \kappa_3^2=9$ and bond lengths
$L_1=10\pi,\, L_2=4\pi,\, L_3=6\pi$.} \label{fcons1}
\end{figure}

Eq.\re{eq13} is the continuity of solution at the vertex, while
Eq.\re{eq14} provides Kirchhoff rule for the heat flux. Using the
prescription, proposed in \ci{Kost}, one can easily make sure that
these boundary conditions provide self-adjointness of the heat
equation on a graph.

Variables in Eq.\re{eq10} can be separated by the substitution
\begin{equation}
u_{j}(x,t)=X_{j}(x)T(t), j=1,2,3, \label{eq15}\end{equation} that
gives rise to equations
\begin{equation}
 X_{j}^{\prime\prime}(x)+\frac{\lambda^{2}}{\kappa_j^2}X_{j}(x)=0,  \label{eq16}\end{equation}

\begin{equation}
T^{\prime}(t)+\lambda^{2}T(t)=0.  \label{eq17}
\end{equation}

From (\ref{eq12})-(\ref{eq14}) we have the following boundary
conditions for $X_{j}(x)$:
\begin{equation}
X_{1}(0)=X_{2}(0)=X_{3}(0), \label{eq18}
\end{equation}
\begin{equation}
 \left.\left(\kappa_1^2X_{1}^{\prime}(x)+
 \kappa_2^2X_{2}^{\prime}(x)+\kappa_3^2
X_{3}^{\prime}(x)\right)\right|_{x=0}=0, \label{eq19}
\end{equation}
\begin{equation}
X_{j}(L_{j})=0. \label{eq20}
\end{equation}

The general solution of equation (\ref{eq16}) can be written as
$$ X_{j}(x)=A_{j}\cos\frac{\lambda}{\kappa_j}(x-L_{j})+ B_{j}\sin\frac{\lambda}{\kappa_j}(x-L_{j})$$
From (\ref{eq20}) we have $ A_{j}=0, $ where the boundary
conditions \re{eq18} -\re{eq20} lead to the following linear
algebraic system (with respect to $B_{j}, j=1,2,3$):
$$ -B_{1}\sin\frac{\lambda}{\kappa_1}L_{1}+ B_{2}\sin\frac{\lambda}{\kappa_2}L_{2}=0, $$
$$ -B_{1}\sin\frac{\lambda}{\kappa_1}L_{1}+ B_{3}\sin\frac{\lambda}{\kappa_3}L_{3}=0, $$
$$ \kappa_1B_{1}\cos\frac{\lambda}{\kappa_1}L_{1}+ \kappa_2B_{2} \cos\frac{\lambda}{\kappa_2}L_{2}+ \kappa_3B_{3} \cos\frac{\lambda}{\kappa_3}L_{3} =0, $$
which gives the following secular equation for finding the
eigenvalues, $\lambda_n$:
\begin{equation}
 \sum_{j=1}^{3}\kappa_j\cot\frac{\lambda}{\kappa_j}L_{j}=0.
 \label{eq21}
\end{equation}

Existence of the roots of Eq.\re{eq21} (which can be easily shown,
e.g., using the Newton's method) implies solvability of
Eq.\re{eq21} on metric graph. Therefore  finding numerically the
roots of Eq.\re{eq21} one can construct complete set of
eigenvalues of the problem given by Eqs.\re{eq10}-\re{eq14}.

Then the general solution of the heat equation on metric star
graph, which describes evolution of the temperature profile, can
be written as
\begin{equation}
 u_{j}(x,t)=\sum_{n=1}^{+\infty}a_{n}^{(j)}
e^{-\lambda_{n}^{2}t}\sin\frac{\lambda_n(x-L_{j})}{\kappa_j}.
 \label{eq24}
\end{equation}
where 
$$ a_{n}^{(j)}= \frac{\underset{i=1}{\overset{3}{\sum}}\underset{0}{\overset{L_i}{\int}}f_{i}(x)
\frac{\sin\frac{\lambda_n(x-L_{i})}{\kappa_i}}{\sin\frac{\lambda_nL_{i}}{\kappa_i}} dx}{\sin\frac{\lambda_nL_j}{\kappa_j}\underset{i=1}{\overset{3}{\sum}}\frac{L_i}{2\sin^2\frac{\lambda_nL_i}{\kappa_i}}}.$$

Fig. \ref{tprof1}  provides evolution of the temperature profile
on each bond of the metric star graph plotted using the solution
of Eq.\re{eq24} for the values of heat conductivity,
$\kappa^2_1=25,\,\kappa^2_2= 4,\,\kappa^2_3 =9$ and the bond
lengths $L_1=10\pi,\, L_2=4\pi,\, L_3=6\pi .$ The initial
condition, i.e. the temperature profile at $t=0$ is chosen as
$f_j(x)=\frac{1}{k_j}\left(\text{cos}\left(\frac{x-L_j}{k_j}\right)-1\right)$.
An important characteristics of the heat diffusion is the heat
flux determined as $Q_j(x,t) = -\kappa_j^2 \frac{\partial
u_j}{\partial x}$.  Fig. \ref{hf1} presents plots of the heat flux
vs coordinate and time on each bond of  star graph for the same
values of heat conductivity and for the same initial condition and
bond lengths as those in Fig. \ref{tprof1}. Fulfilling of the
Kirchhoff rule by the heat flux can be seen from  Fig.
\ref{fcons1}, where time-dependence of the heat flux at the
vertex, $Q_j(0,t)$ is plotted for the same values of $\kappa_j$
and $L_j$ as those in Figs. \ref{tprof1} and \ref{hf1}.

\section{Extension to other graphs}
\begin{figure}[th!]
\includegraphics[width=70mm]{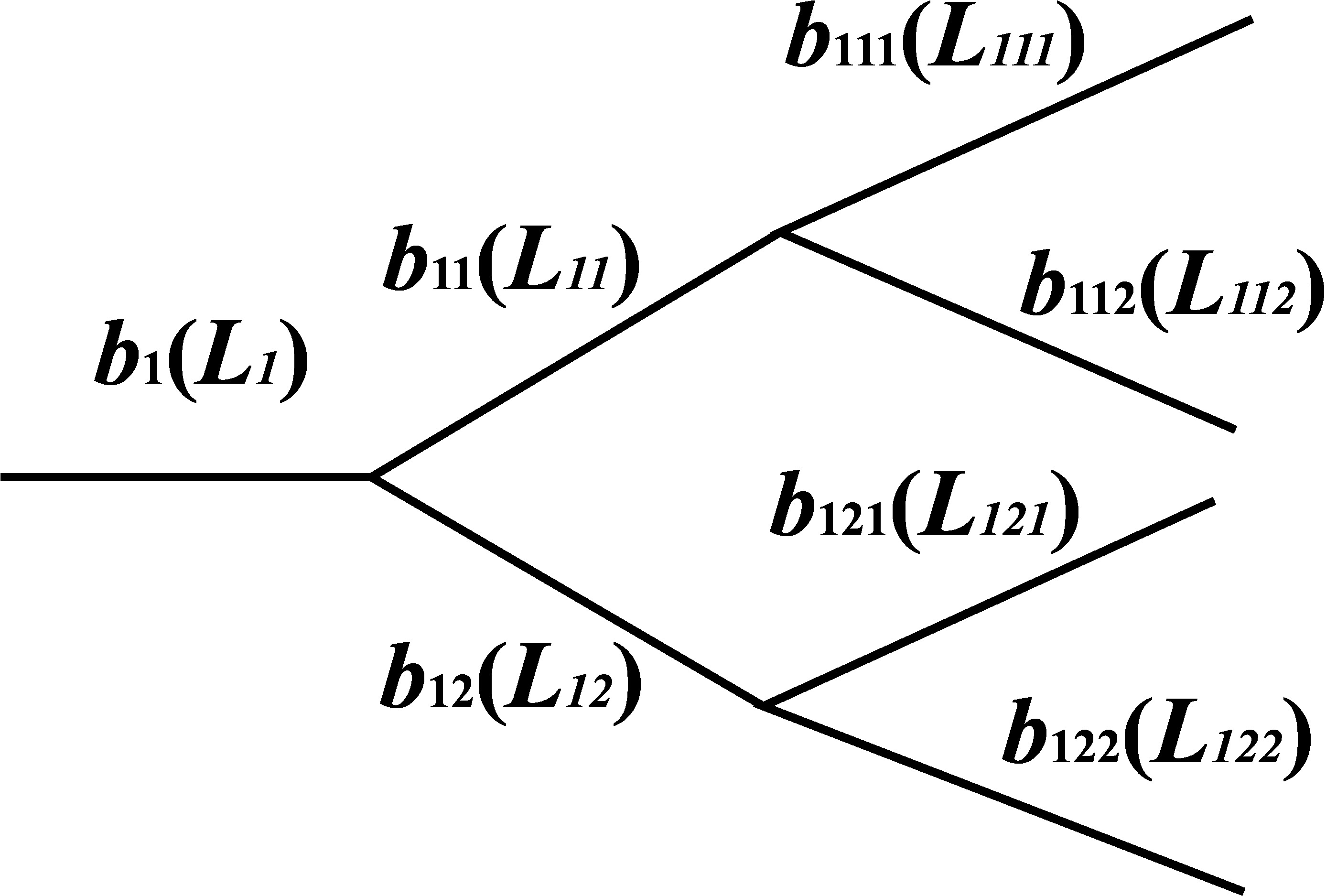}
\vspace{3mm} \caption{Tree graph. $x_1\in [0,L_1], x_{1i} \in
[0,L_{1i}]$, and $x_{1ij} \in [0,L_{1ij}]$ with $i=1,2;j=1,2$.}
\label{tree}
\end{figure}

The above treatment can be easily extended to other graph
topologies, such as tree and loop graphs. The tree graph (see Fig.
\ref{tree}) consists of three subgraphs $b_1, (b_{1i}),
(b_{1ij})$, where $i,j$ run over the given bonds of a subgraph. On
each bond $b_1, b_{1i}, b_{1ij}$ we have  heat equation given by
\be \frac{\partial u_{b}}{\partial t}=\kappa_b^2\frac{\partial^{2}
u_{b}}{\partial x^{2}}, \,\kappa_b>0 \label{he2}\ee for which the
initial and boundary conditions can be written as \be
u_b(x,0)=f_b(x),\,0<x<L_b, \ee \be u_{1}(0,t)=0,
u_{1ij}(L_{1ij},t)=0, i=1,2; j=1,2 \ee

\begin{figure}[th!]
\includegraphics[width=70mm]{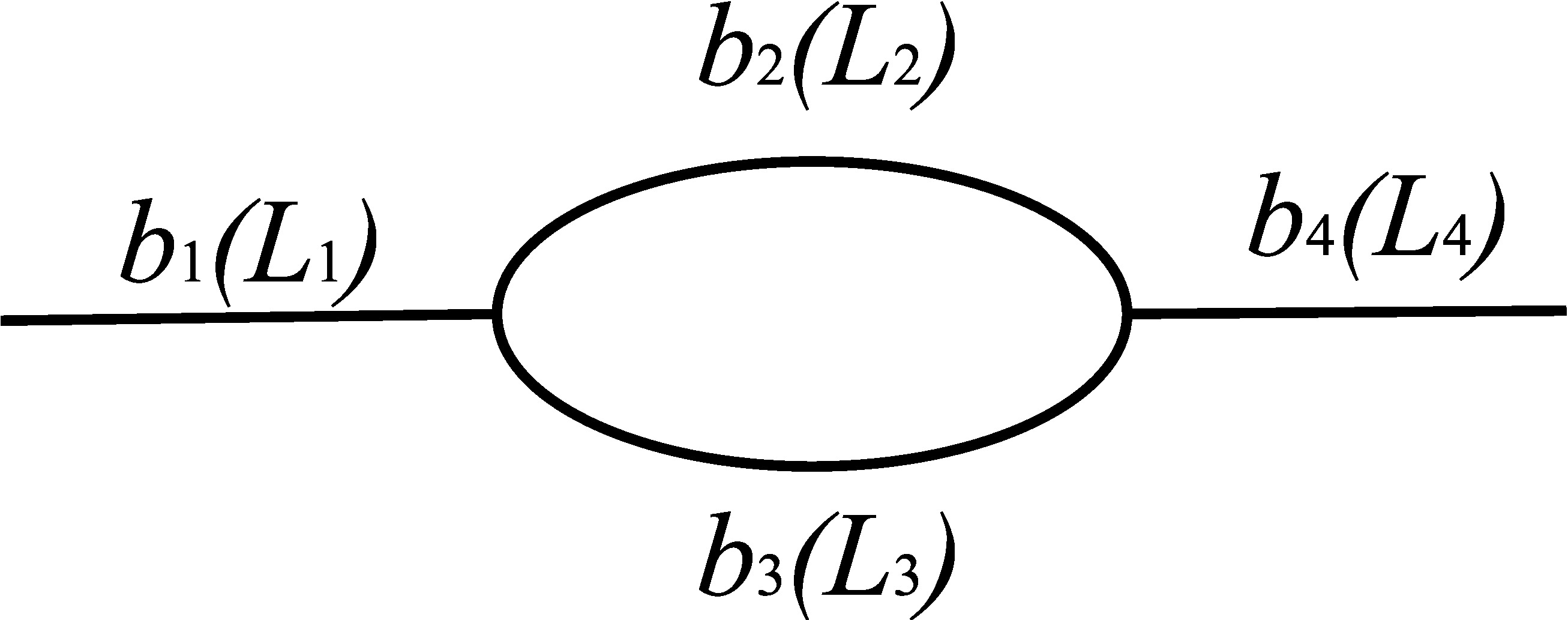}
\caption{Loop graph. $x_{i} \in [0,L_i]$ with $i=1,2,3,4$.}
\label{loop}
\end{figure}

\be u_{1}(L_{1},t)=u_{1i}(0,t), i=1,2 \ee \be
u_{1i}(L_{1i},t)=u_{1ij}(0,t), i=1,2; j=1,2 \ee \be
\left.\kappa_1^2\frac{\partial u_{1}}{\partial
x}\right|_{x=L_{1}}-
\sum_{i=1}^{2}\left.\kappa_{1i}^2\frac{\partial u_{1i}}{\partial
x}\right|_{x=0}=0, i=1,2 \ee \be \left.\kappa_{1i}^2\frac{\partial
u_{1i}}{\partial x}\right|_{x=L_{1i}}-
\sum_{j=1}^{2}\left.\kappa_{1ij}^2\frac{\partial u_{1ij}}{\partial
x}\right|_{x_{j}=0}=0, i=1,2. \ee

Variables in Eq.\re{he2} can be separated and we get from the
boundary conditions, the secular equation for finding the
eigenvalues, $\lambda_n$ that allows to obtain the complete set of
the eigenvalues and eigenfunctions similarly to that for the star
graph.

For the loop graph presented in Fig. \ref{loop}, we have
\begin{equation}
\frac{\partial}{\partial
t}u_{j}=\kappa_j^2\frac{\partial^{2}}{\partial
x^{2}}u_{j},\,\kappa_j>0 \label{eq25}
\end{equation}
\begin{equation}
u_{j}(x,0)=f_{j}(x) \label{eq26}
\end{equation}
\begin{equation}
u_{1}(0,t)=u_{4}(L_{4},t)=0 \label{eq27}
\end{equation}
\begin{equation}
u_{1}(L_{1},t)=u_{2}(0,t)=u_{3}(0,t) \label{eq28}
\end{equation}
\begin{equation}
u_{2}(L_{2},t)=u_{3}(L_{3},t)=u_{4}(0,t) \label{eq29}
\end{equation}
\begin{equation}
\left.\kappa_1^2\frac{\partial u_{1}}{\partial x}\right|_{x=L_{1}}
-\left.\kappa_2^2\frac{\partial u_{2}}{\partial x}\right|_{x=0}
-\left.\kappa_3^2\frac{\partial u_{3}}{\partial x}\right|_{x=0}=0.
\label{eq30}
\end{equation}
\begin{equation}
\left.\kappa_2^2\frac{\partial u_{2}}{\partial x}\right|_{x=L_{2}}
+\left.\kappa_3^2\frac{\partial u_{3}}{\partial
x}\right|_{x=L_{3}} -\left.\kappa_4^2\frac{\partial
u_{4}}{\partial x}\right|_{x=0}=0. \label{eq31}
\end{equation}

Separating variables by substitution \re{eq15} we get
Eqs.\re{eq16} and \re{eq17} with the boundary conditions given by
\begin{equation}
X_{1}(0)=X_{4}(L_{4})=0.
 \label{eq35}
\end{equation}
\begin{equation}
X_{1}(L_{1})=X_{2}(0)=X_{3}(0).
 \label{eq36}
\end{equation}
\begin{equation}
X_{2}(L_{2})=X_{3}(L_{3})=X_{4}(0).
 \label{eq37}
\end{equation}
\begin{equation}
\left.\kappa_1^2X_{1}'(x)\right|_{x=L_{1}}-\left.\kappa_2^2X_{2}'(x)\right|_{x=0}-\left.\kappa_3^2X_{3}'(x)\right|_{x=0}=0.
 \label{eq38}
\end{equation}
\begin{equation}
\left.\kappa_2^2X_{2}'(x)\right|_{x=L_{2}}+\left.\kappa_3^2X_{3}'(x)\right|_{x=L_{3}}-\left.\kappa_4^2X_{4}'(x)\right|_{x=0}=0.
 \label{eq39}
\end{equation}
General solution can be written as
$$
X_{j}(x)=A_{j}\cos\frac{\lambda}{\kappa_j}(x-L_{j})+B_{j}\sin\frac{\lambda}{\kappa_j}(x-L_{j}),
j={1,2,3,4} $$

After some algebra we get the following system of equations from
which we can find $\lambda_n$, $A_j$ and $B_j$: \vskip 1cm

$$
A_1\cos\frac{\lambda}{\kappa_1}L_1-B_1\sin\frac{\lambda}{\kappa_1}L_1
$$
$$
A_4=0
$$
$$
A_{1}-A_{2}\cos\frac{\lambda}{\kappa_2}L_{2}+B_{2}\sin\frac{\lambda}{\kappa_2}L_{2}=0
$$
$$
A_{1}-A_{3}\cos\frac{\lambda}{\kappa_3}L_{3}+B_{3}\sin\frac{\lambda}{\kappa_3}L_{3}=0
$$
$$ A_{2}-A_{3}=0 $$
$$ A_{2}-A_4+B_{4}\sin\frac{\lambda}{\kappa_4}L_{4}=0 $$
\begin{eqnarray}
\kappa_1B_{1}- \kappa_2A_{2}\sin\frac{\lambda}{\kappa_2}L_{2}-\kappa_2B_{2}\cos\frac{\lambda}{\kappa_2}L_{2}\nonumber\\
-\kappa_3A_{3}\sin\frac{\lambda}{\kappa_3}L_{3}-\kappa_3B_{3}\cos\frac{\lambda}{\kappa_3}L_{3}=0\nonumber
\end{eqnarray}
$$ \kappa_2B_{2}+\kappa_3B_{3}-\kappa_4A_{4}\sin\frac{\lambda}{\kappa_4}L_{4}-\kappa_4B_{4}\cos\frac{\lambda}{\kappa_4}L_{4}=0$$

Eigenvalues, eigenfunctions and general solutions can be found
similarly to those for star and tree graphs.

\section{Thermal diffusion in long networks: Metric graphs with semi-infinite bonds}

Consider the star graph with three semi-infinite bonds $b_j,\,j=1,2,3$ as $b_1\sim(-\infty;0],\,b_{2,3}\sim[0;+\infty)$. On each bond of this star graph we have the following heat equation given by
\begin{eqnarray}
    \frac{\partial u_j}{\partial t}=k_j^2\frac{\partial^2u_j}{\partial x^2},\label{heqsr1}
\end{eqnarray}
with the following vertex boundary conditions
\begin{eqnarray}
    &&\kappa_1u_1(0,t)=\kappa_2u_2(0,t)=\kappa_3u_3(0,t),\label{heqsr2}\\
    &&\left.\kappa_1\frac{\partial u_1}{\partial x}\right|_{x=0}=\left.\kappa_2\frac{\partial u_2}{\partial x}\right|_{x=0}+\left.\kappa_3\frac{\partial u_3}{\partial x}\right|_{x=0}.\label{heqsr3}
\end{eqnarray}

The solution of Eq. (\ref{heqsr1}) without vertex boundary conditions is
\begin{eqnarray}
    u_j(x,t)=\frac{1}{2\sqrt{\pi \kappa_j^2t}}e^{-\frac{(x-x_{0j})^2}{4\kappa_j^2t}},\label{heqsr4}
\end{eqnarray}
where $x_{0j}=\kappa_j,\,j=1,2,3$. After satisfying the vertex boundary conditions (\ref{heqsr2})-(\ref{heqsr3}) we have the following sum rule
\begin{eqnarray}
    \frac{1}{\kappa_1}=\frac{1}{\kappa_2}+\frac{1}{\kappa_3}.\label{heqsr6}
\end{eqnarray}

\begin{figure}[!htbp]
\centering
\includegraphics[width=90mm]{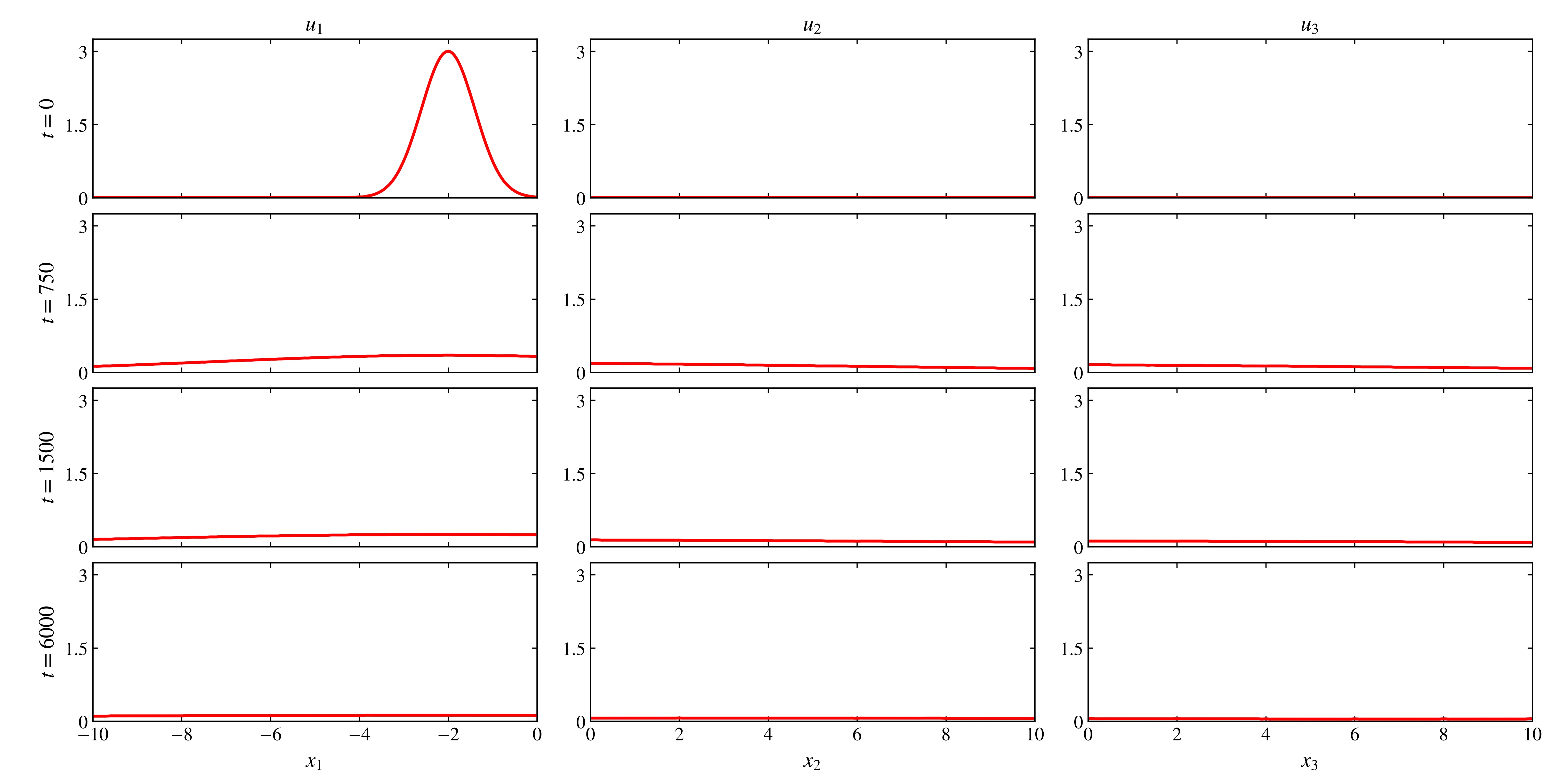}
\caption{Evolution of the temperature profile on the star graph when the sum rule~\eqref{heqsr6},
$\frac{1}{\kappa_1}=\frac{1}{\kappa_2}+\frac{1}{\kappa_3}$, is satisfied, with
$\kappa_1=\frac{\kappa_2\kappa_3}{\kappa_2+\kappa_3}\approx0.1364$,
$\kappa_2=0.25$, and $\kappa_3=0.30$.
The left, middle, and right columns show the temperature distributions on bonds 1, 2, and 3.}
\label{prf1}
\end{figure}

\begin{figure}[!htbp]
\centering
\includegraphics[width=90mm]{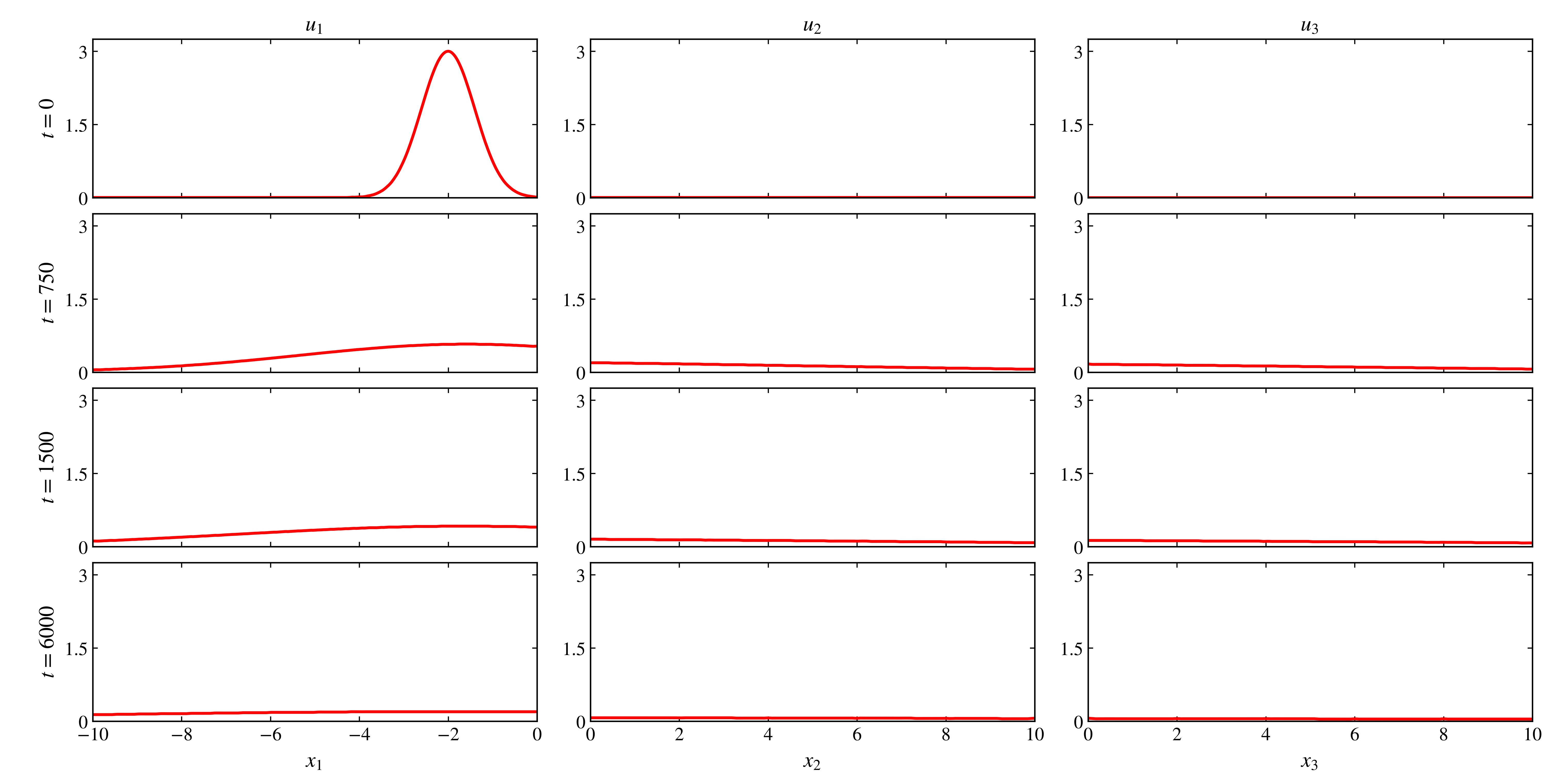}
\caption{Evolution of the temperature profile on the star graph when the sum rule~\eqref{heqsr6} is broken, i.e.\ when
$\frac{1}{\kappa_1}\neq\frac{1}{\kappa_2}+\frac{1}{\kappa_3}$, with
$\kappa_1=0.09$, $\kappa_2=0.25$, and $\kappa_3=0.30$.
The left, middle, and right columns show the temperature distributions on bonds 1, 2, and 3.}
\label{prf2}
\end{figure}

Fig.~\ref{prf1} presents the plots of the temperature profile at
different time moments for the case when the coefficients $\kappa_j$
fulfill the sum rule given by Eq.~\re{heqsr6}. Similar plots for the
case when the sum rule in Eq.~\re{heqsr6} is broken are presented in
Fig.~\ref{prf2}. Comparing these figures, one can conclude that the
diffusion is more rapid when the sum rule is fulfilled. Also, the
absence of thermal backflow can be seen in both cases.

Consider the tree graph with bonds $b_1\sim(-\infty;0],\,b_{1i}\sim[0;L_{1i}],\,b_{1ij}\sim[0;+\infty)$. On each bond of this star graph we have the following heat equation given by
\begin{eqnarray}
    \frac{\partial u_b}{\partial t}=k_b^2\frac{\partial^2u_b}{\partial x^2},\label{heqsr11}
\end{eqnarray}
with the following boundary conditions at vertices
\begin{eqnarray}
    &&\kappa_1u_1(0,t)=\kappa_{11}u_{11}(0,t)=\kappa_{12}u_{12}(0,t),\label{heqsr12}\\
    &&\left.\kappa_1\frac{\partial u_1}{\partial x}\right|_{x=0}=\left.\kappa_{11}\frac{\partial u_{11}}{\partial x}\right|_{x=0}+\left.\kappa_{12}\frac{\partial u_{12}}{\partial x}\right|_{x=0},\label{heqsr13}\\
    &&\kappa_{1i}u_{1i}(L_{1i},t)=\kappa_{1ij}u_{1ij}(0,t),\,i,j=1,2,\label{heqsr14}\\
    &&\left.\kappa_{1i}\frac{\partial u_{1i}}{\partial x}\right|_{x=L_{1i}}=\left.\kappa_{1i1}\frac{\partial u_{1i1}}{\partial x}\right|_{x=0}+\left.\kappa_{1i2}\frac{\partial u_{1i2}}{\partial x}\right|_{x=0},\,i=1,2.\label{heqsr15}
\end{eqnarray}

The solution of Eq. (\ref{heqsr11}) without boundary conditions is
\begin{eqnarray}
    u_b(x,t)=\frac{1}{2\sqrt{\pi \kappa_b^2t}}e^{-\frac{(x-x_{0b})^2}{4\kappa_b^2t}},\label{heqsr16}
\end{eqnarray}
where $x_{01}=\kappa_1,\,x_{01i}=\kappa_{1i},\,x_{01ij}=-\frac{\kappa_{1ij}}{\kappa_{1i}}(L_{1i}-\kappa_{1i}),\,i,j=1,2$. After satisfying the vertex boundary conditions (\ref{heqsr2})-(\ref{heqsr3}) we have the following sum rule
\begin{eqnarray}
    &&\frac{1}{\kappa_{1}}=\frac{1}{\kappa_{11}}+\frac{1}{\kappa_{12}},\nonumber\\
    &&\frac{1}{\kappa_{1i}}=\frac{1}{\kappa_{1i1}}+\frac{1}{\kappa_{1i2}},\,i=1,2.\label{heqsr18}
\end{eqnarray}

Consider the tree graph with bonds $b_1\sim(-\infty;0],\,b_{2,3}\sim[0;L],\,b_{4}\sim[0;+\infty)$. On each bond of this star graph we have the following heat equation given by (\ref{heqsr11}) with the following boundary conditions at vertices
\begin{eqnarray}
    &&\kappa_1u_1(0,t)=\kappa_2u_2(0,t)=\kappa_3u_3(0,t),\nonumber\\
    &&\kappa_2u_2(L,t)=\kappa_3u_3(L,t)=\kappa_4u_4(0,t),\nonumber\\
    &&\left.\kappa_1\frac{\partial u_1}{\partial x}\right|_{x=0}=\left.\kappa_{2}\frac{\partial u_{2}}{\partial x}\right|_{x=0}+\left.\kappa_{3}\frac{\partial u_{3}}{\partial x}\right|_{x=0},\nonumber\\
    &&\left.\kappa_2\frac{\partial u_2}{\partial x}\right|_{x=L}+\left.\kappa_{3}\frac{\partial u_{3}}{\partial x}\right|_{x=L}=\left.\kappa_{4}\frac{\partial u_{4}}{\partial x}\right|_{x=0},\label{heqsr19}
\end{eqnarray}
The solution of Eq. (\ref{heqsr11}) without boundary conditions (\ref{heqsr19}) is (\ref{heqsr16}), where $\kappa_2=\kappa_3=\kappa,\,x_{01}=\kappa_1,\,x_{02}=x_{03}=\kappa,\,x_{04}=-\frac{\kappa_4}{\kappa}(L-\kappa)$. Fulfilling the boundary conditions (\ref{heqsr19}) we have the following relations
\begin{eqnarray}
    \kappa_1=\kappa_4=\frac{\kappa}{2}.\label{heqsr20}
\end{eqnarray}

\section{Thermal diffusion in nonlinear regime}

The above model for the linear heat diffusion in networks can be
extended to the case of nonlinear regime, using a nonlinear heat
equation on metric graph.  Here we demonstrate it for a star graph
with three semi-infinite bonds.  Consider the following nonlinear
heat equation on a star graph with the  bonds
$b_1\sim(-\infty;0),\,b_{2,3}\sim(0;+\infty)$:
\begin{equation}
\frac{\partial u_j}{\partial
t}-\kappa_j^2\frac{\partial^2u_j}{\partial
x^2}=-2\beta_j^2u_j^3,\,x\in b_j,\,t>0\label{nlheq}
\end{equation}
for which the  vertex boundary conditions are imposed as
\begin{eqnarray}
&\beta_1u_1(0,t)=\beta_2u_2(0,t)=\beta_3u_3(0,t),\nonumber\\
&\left.\kappa_1^2\frac{\partial u_1}{\partial
x}\right|_{x=0}=\left.\kappa_2^2\frac{\partial u_2}{\partial
x}\right|_{x=0}+\left.\kappa_3^2\frac{\partial u_3}{\partial
x}\right|_{x=0}.\label{bc1}
\end{eqnarray}
First boundary condition provides continuity of the solution
weight, while second one implies that the heat flux should fulfill
Kirchhoff rule at the vertex of graph.
 Solution of the equation (\ref{nlheq})
(without boundary conditions) can be written as \ci{NLHE1}
\begin{equation}
u_j(x,t)=\frac{x/\kappa_j-x_{0}}{\beta_j}\text{sd}\left((x/\kappa_j-x_{0})^2+6t,\frac{1}{\sqrt{2}}\right).\label{sol1}
\end{equation}
Fulfilling the boundary conditions (\ref{bc1}) by this solution is
possible if coefficients  $\beta_j,\,\kappa_j,\,j=1,2,3$ obey the
following (constraints) sum rule:
\begin{eqnarray}
\frac{\kappa_1}{\beta_1}=\frac{\kappa_2}{\beta_2}+\frac{\kappa_3}{\beta_3}.\label{constrain1}
\end{eqnarray}
Eq.\re{constrain1} presents the condition for integrability of
nonlinear heat equation on metric star graph.
\begin{figure}[th!]
\includegraphics[width=90mm]{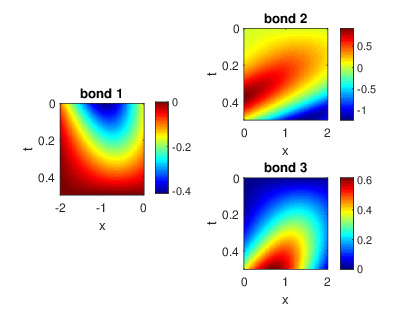}
\vspace{1mm} \caption{(Color online) Evolution of the temperature
profile plotted using the solution of the problem
(\ref{nlheq})-(\ref{bc1}) for  $\beta_1=\beta_2=\beta_3=3$,
$\kappa_1^2=9$, $\kappa_2^2=1$, $\kappa_3^2=4$ and
$L_1=L_2=L_3=2$.} \label{tprof2}
\end{figure}

\begin{figure}[th!]
\includegraphics[width=90mm]{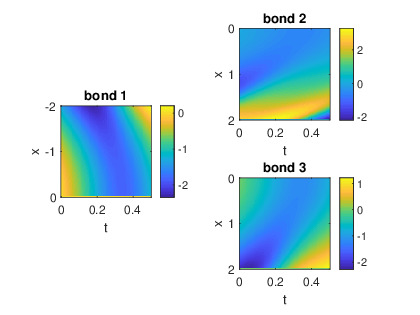}
\vspace{1mm} \caption{(Color online) Heat flux plotted using the
solution of the problem \re{nlheq}-\re{bc1} for
$\beta_1=\beta_2=\beta_3=3$, $\kappa_1^2=9$, $\kappa_2^2=1$,
$\kappa_3^2=4$ and $L_1=L_2=L_3=2$.} \label{hf2}
\end{figure}

\begin{figure}[th!]
\includegraphics[width=90mm]{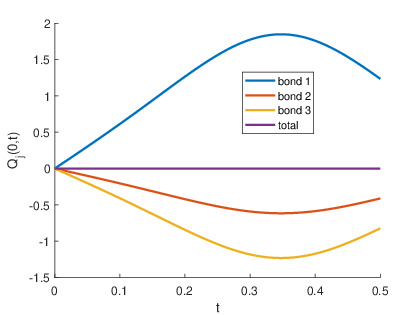}
\vspace{1mm} \caption{(Color online) Time dependence of heat flux
at the vertex calculated from each bond of the star graph
described by Eqs.\re{nlheq}-\re{bc1} for
$\beta_1=\beta_2=\beta_3=3$, $\kappa_1^2=9$, $\kappa_2^2=1$,
$\kappa_3^2=4$ and $L_1=L_2=L_3=2$.} \label{fcons2}
\end{figure}

Fig. \ref{tprof2}
present evolution of the temperature profile plotted using
Eq.\re{sol1} for the case when the sum rule given by
Eq.\re{constrain1} is fulfilled. Corresponding plot of the heat
flux on each bond is presented in Fig. \ref{hf2}. Both temperature
profile and flux are completely different those for linear case.
In nonlinear regime the flux through the vertex becomes very weak
when time elapses, while temperature profile is almost uniformly
over whole first bond, while in second and third bonds it is
localized at the middle of the bond. Fulfilling of the Kirchhoff
rule by the heat flux can be seen from  Fig. \ref{fcons2}, where
time-dependence of the heat flux at the vertex, $Q_j(0,t)$ is
plotted.
\section{Conclusions}
We studied thermal diffusion in branched structures modelled in terms of heat equation on metric graphs. The regimes of linear and nonlinear diffusion are considered. Exact analytical solutions of linear heat equation on simple metric graphs are obtained. Temperature profiles and heat flux are plotted for both regimes. The boundary conditions at the graph nodes are derived from the Kirchhoff rule. The linear diffusion regime is reduced to solving the time-independent linear heat equation on metric graphs.  For nonlinear thermal diffusion regime, exact solutions are obtained for the case, when nonlinearity coefficient fulfills some constraint given in terms of simple sum rule for heat conductivity coefficients. The above models can be applied for the study of linear and nonlinear heat diffusion in different branched materials such as polymers, carbon nanotube networks, DNA and different low-dimensional networks.
\section*{ACKNOWLEDGEMENTS}
We acknowledge the funding provided by the Grant of the Agency for Innovative Development under the Ministry of Higher Education, Science and Innovation of the Republic of Uzbekistan (FL-882406333).

\end{document}